\documentclass{iopjournal}
\usepackage{tikz}
\usepackage{lineno}
\usepackage{placeins}
\usetikzlibrary{arrows.meta, calc}
\newcommand{\OSECHIthree}[2]{%
\begin{scope}[shift={#1},rotate=#2]

  \draw[thick]
    (-1.25,-0.35) rectangle (1.25,0.35);

  \draw[thick]
    (-1.10,-0.27) rectangle (1.10,-0.13);

  \draw[thick]
    (-1.10,-0.07) rectangle (1.10,0.07);

  \draw[thick]
    (-1.10,0.13) rectangle (1.10,0.27);

\end{scope}
}

\begin{document}

\articletype{Paper} %	 e.g. Paper, Letter, Topical Review...

\title{Measuring the zenith-angle dependence of cosmic-ray muon intensity with two compact OSECHI detectors: from outreach activities to undergraduate research projects}
\author{Ryota~Futatsugi$^{1}$, Mami~Kiriyama$^{1}$, Motoko~Fujiwara$^{2,3}$\orcid{0000-0002-9920-709X}, Yuuki~Nakano$^{3,*}$\orcid{0000-0003-1572-3888}, Takeshi~Nakamori$^{4}$\orcid{0000-0002-7308-2356}, Masayoshi~Shoji$^{5}$\orcid{0000-0003-2554-2298}, Shota~Takahashi$^{6, 7}$\orcid{0000-0002-2796-8682}, Kazuki~Ueno$^{8}$\orcid{0000-0002-4791-5203}, Chihiro~Yamada$^{8}$\orcid{0009-0002-5211-7019}, and Tamaki~Yoshioka$^{9}$\orcid{0000-0001-5601-010X}}

\affil{$^{1}$Graduate School of Science and Engineering, University of Toyama, 3190 Gofuku, Toyama 930-8555, Japan}

\affil{$^{2}$Department of Physics, Kyushu University, 744 Motooka, Nishi-ku, Fukuoka 819-0395, Japan}

\affil{$^{3}$Faculty of Science, University of Toyama, 3190 Gofuku, Toyama 930-8555, Japan}

\affil{$^{4}$Department of Physics, Yamagata University, 1-4-12 Kojirakawa-machi, Yamagata-city, 990-8560, Japan}

\affil{$^{5}$Institute for Particle and Nuclear Studies, High Energy Accelerator Research Organization~(KEK), Tsukuba, Ibaraki, 305-0801, Japan}

\affil{$^{6}$Kobayashi-Maskawa Institute for the Origin of Particles and the Universe, Nagoya University, Nagoya, Aichi, 464-8602, Japan}

\affil{$^{7}$Nagoya University, Furou-cho, Chikusa-ku, Nagoya, Aichi, 464-8602, Japan}

\affil{$^{8}$Department of Physics, The University of Osaka, 1-1 Machikaneyama-cho, Toyonaka, Osaka, 560-0043, Japan}

\affil{$^{9}$Faculty of Arts and Science, Kyushu University, 744 Motooka, Nishi-ku, Fukuoka 819-0395, Japan}

\affil{$^*$Corresponding author}

\email{ynakano@sci.u-toyama.ac.jp}


%\linenumbers

\begin{abstract}
Cosmic-ray muons provide an accessible way for secondary-school and undergraduate students to investigate particle physics through direct measurement. We developed and evaluated a laboratory programme using two compact OSECHI~(Outreach \& Science Education Cosmic-ray Hunting Instrument) detectors to measure the zenith-angle dependence of the ground-level muon rate. The core activity is designed as a one-week laboratory exercise. Students compare coincidence rates at a few selected angles while learning about scintillation detection, coincidence logic, directional selection, statistical uncertainty, and model fitting. For the dataset reported here, we recorded coincidences at nine zenith angles over a total live time of $28$~days. The eight settings from $0^{\circ}$ to $72^{\circ}$ accounted for $24.5$~days of live time. Fitting $R(\theta) = R_{0} \cos^{n} \theta$ to the coincidence rates at these settings gave $n = 1.84\pm0.14$~(statistical uncertainty). The measured event rates demonstrate the statistical feasibility of investigating the zenith-angle dependence within a one-week laboratory exercise. The use of the same compact detector system provides a pathway from introductory cosmic-ray detection exercises to quantitative undergraduate research.

\end{abstract}

\section{Introduction and educational motivation}

Experiments in particle and astroparticle physics are often difficult to introduce in secondary education because conventional research instruments are large, expensive, and technically demanding. Cosmic-ray muons provide an exception: they are continuously available at ground level and can be detected with compact scintillation instruments. Hence, educational activities using portable detectors, such as CosmicWatch~\cite{Axani:2018qzs}, Cosmic Ray Cube~(CRC)~\cite{Veronesi:2021are}, and smartphones~\cite{Vandenbroucke2016}, have been developed to give students direct experience of naturally occurring high-energy particles. Many introductory cosmic-ray activities are based on observing individual counts or comparing event rates at a small number of locations. Such demonstrations are useful for showing that cosmic radiation exists, but they do not necessarily include the complete process of an experimental investigation. For an extended inquiry-based activity, students should be able to formulate a prediction, control an experimental variable, collect sufficient data, and compare the result with theoretical predictions and other experimental measurements by performing statistical tests. Measuring the zenith-angle dependence of the muon rate is well suited to this purpose because rotating a compact telescope selects muons arriving from different directions. Over the angular range of interest, the muon intensity can be described by the empirical relation~$I(\theta)=I_{0}\cos^n\theta$. 

OSECHI~(Outreach \& Science Education Cosmic-ray Hunting Instrument) was developed as a compact and low-cost detector for outreach and educational purposes~\cite{Ueno:2023uik, Ohtsuka:2023zwv, yamada:2026}. Its three scintillator layers introduce students to scintillation detection, silicon photomultipliers, and coincidence logic, while the digital readout provides data that can be analysed using counting statistics and model fitting. In the programme considered here, students first confirm stable detector operation, set the comparator threshold voltages, acquire data at several zenith angles, and determine the index~$n$. This programme is suitable for advanced secondary-school outreach or an introductory undergraduate laboratory and can be completed in approximately one week with limited continuous supervision. Students can typically collect enough data in one or two days to measure the coincidence rate, leaving time during the week for detector setup and data analysis. The same apparatus also provides sufficient scope for a longer undergraduate research project. More advanced work may include modelling the surrounding building material, estimating the momentum threshold, and comparing the measured exponent with other experimental measurements. Therefore, the experiment allows the level of independence and quantitative analysis to be adjusted to the students' background and the duration of the project. 

The purpose of the present study is to establish a quantitative experimental basis for both short-term and long-term implementations using the same detector system. We first use the measured coincidence rates to estimate the exposure times and statistical precision achievable within the timescale of a short student activity. We then evaluate which aspects of the detector operation and analysis can support a more extensive undergraduate research project. The present work evaluates technical and practical feasibility rather than student learning outcomes.

This paper is organised as follows. Section~\ref{sec:detector} describes the OSECHI detector and its readout system. Section~\ref{sec:method} presents the experimental procedure and coincidence analysis. Section~\ref{sec:result} reports the measured angular dependence and compares the fitted exponent with previous measurements. Section~\ref{sec:program} discusses further educational applications of the OSECHI detector, and Section~\ref{sec:conclusion} concludes this study.

\section{The OSECHI detector} \label{sec:detector}

\subsection{Overview and structure} \label{sec:structure}

\begin{figure}[h]
    \centering
        \includegraphics[width=0.8\textwidth]{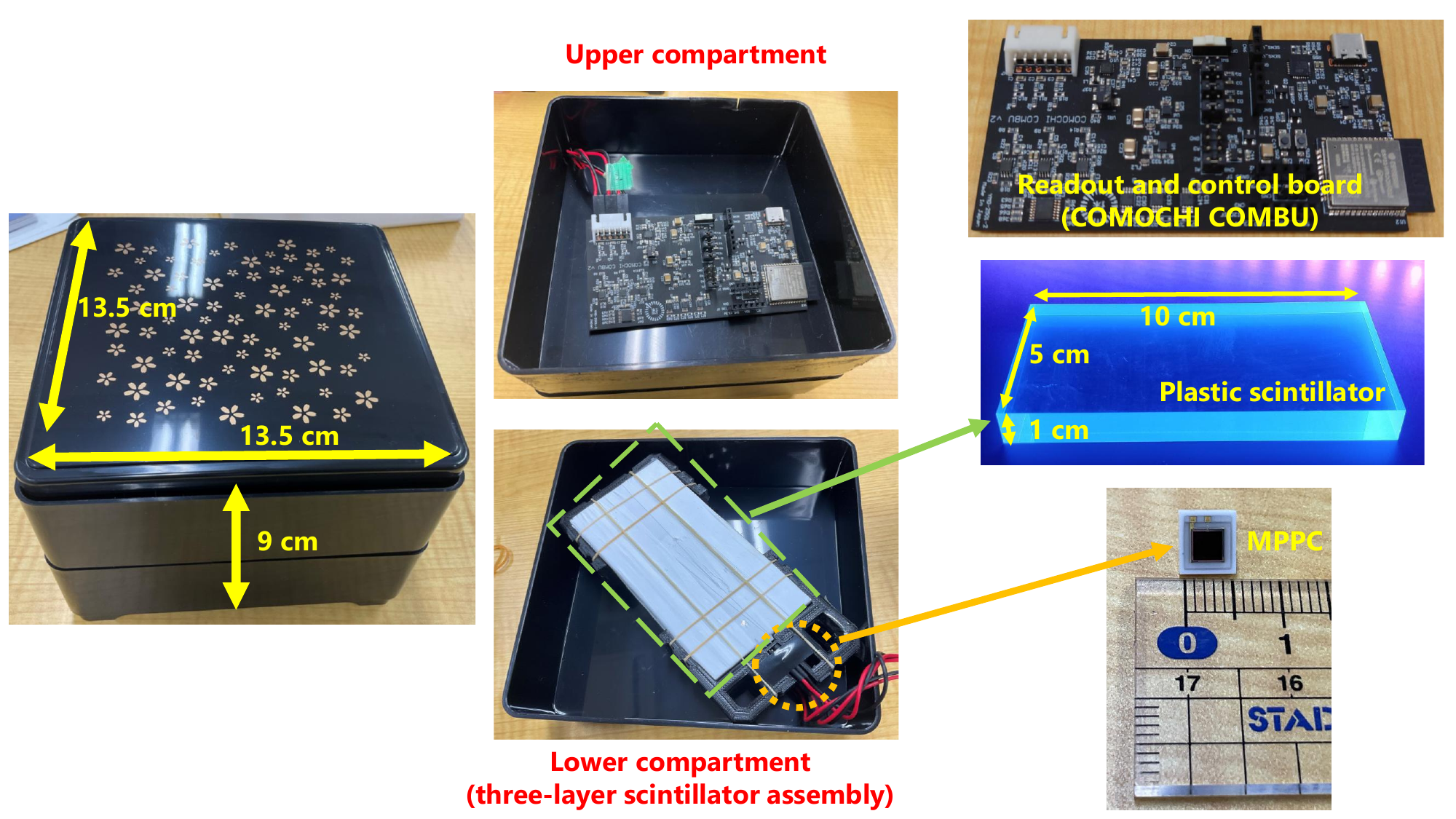}
        \caption{One OSECHI detector is shown assembled on the left and open in the centre. The upper compartment houses the readout and control board~(COMOCHI COMBU). The lower compartment contains a stack of three wrapped plastic scintillators, each coupled to its own multi-pixel photon counter~(MPPC). The photographs on the right show, from top to bottom, the board, an unwrapped scintillator, and an MPPC.}
    \label{fig:detector}
\end{figure}

The OSECHI detector is housed in a two-level enclosure with external dimensions of approximately
$13.5~\mathrm{cm} \times 13.5~\mathrm{cm} \times 9~\mathrm{cm}$. Figure~\ref{fig:detector} shows the assembled detector and the contents of its two compartments. The lower compartment contains three stacked plastic-scintillator layers and their photosensors, while the upper compartment houses a dedicated readout and control board named COMOCHI COMBU~(COsmic MuOn CHaining Interface,
Control Operation \& Measurement Board Unit)\footnote{The names OSECHI and COMOCHI COMBU refer to
traditional Japanese New Year cuisine. \textit{Osechi} is a collection of dishes served in tiered boxes called \textit{jubako}, which inspired the design of the detector enclosure. \textit{Komochi kombu}~(kelp with herring roe) is one of these dishes.}. The board provides signal processing, detector control, and communication with an external computer. This compact two-level design separates the muon detection components from the readout electronics while keeping the complete detector portable.

\subsection{Scintillator and photosensor} \label{sec:scin}

Each detector layer consists of an EJ-200 plastic scintillator with dimensions of $1~\mathrm{cm} \times 5~\mathrm{cm} \times 10~\mathrm{cm}$. Except for the photosensor coupling region, each scintillator is wrapped in aluminised Mylar film. The aluminised film reflects some of the escaping scintillation light back into the scintillator, improving light collection. Each scintillator is optically coupled to a Hamamatsu S13360-3075CS multi-pixel photon counter~(MPPC) using BC-630 optical grease~(Saint-Gobain). When a charged particle crosses the scintillator, the MPPC converts the resulting scintillation light into an electrical pulse.

\subsection{Electronics and readout}

The electrical pulse from each MPPC is amplified on the COMOCHI COMBU board and subsequently processed through two separate signal paths: digital and analogue. In the digital path, a comparator generates a hit signal when the pulse amplitude exceeds a software-controlled threshold supplied by a digital-to-analogue converter. Threshold scans can therefore be used to distinguish noise-dominated and signal-dominated operating regions.

In the analogue path, the pulse-height signal from one selected channel is captured by a peak-hold circuit and digitised by the analogue-to-digital converter of the ESP32 microcontroller. The ESP32 records the three-channel hit pattern, pulse-height value, and timestamp, and transfers the event data to an external computer through a USB serial connection. In the present measurement, each OSECHI detector was connected to a Raspberry Pi~5, which received and stored the event data. 

The same USB connection supplies power, while the board provides the bias and control voltages required for the MPPCs. Within each OSECHI detector, we identified muon candidates by requiring coincident hits in all three scintillator layers.

\section{Method and analysis} \label{sec:method}

This section describes the experimental strategy used to measure the zenith-angle dependence of cosmic-ray muons. We first introduce the physics motivation. We then describe how we evaluated the performance of each detector and used the event
timestamps to identify coincidences between the two detectors.

\subsection{Physics motivation}

Primary cosmic rays interact with nuclei in the upper atmosphere and produce cascades containing pions and kaons. Although atmospheric muons are unstable particles with a mean proper lifetime of approximately $2.2~\mu$s in vacuum~\cite{ParticleDataGroup:2024cfk}, relativistic time dilation increases their lifetime in the laboratory frame, allowing a substantial fraction of them to reach the Earth's surface. Cosmic-ray muons produced in the atmosphere are therefore experimentally accessible with compact ground-level detectors. 

The survival probability depends on the distance travelled from the production region to the detector. Muons arriving at larger zenith angles traverse a greater atmospheric slant depth and have a longer flight path relative to their decay length. The competition between the atmospheric path length and the relativistic decay length contributes to the zenith-angle dependence of the ground-level muon intensity. Over a restricted range of muon momenta and zenith angles, this dependence is commonly parameterised as

\begin{equation}
    I(\theta)=I_{0}\cos^{n}\theta, 
\end{equation}

\noindent where $I_{0}$ is the vertical intensity and the index~$n$ depends on the momentum threshold, altitude, and detector acceptance. At ground level, the index~$n$ is typically close to $2$ for cutoff momenta below about $1~\mathrm{GeV}/c$~\cite{Grieder:2001ct}.

\subsection{Selection of the arrival direction}

\begin{figure}[t]
\centering
\begin{minipage}[t]{0.57\textwidth}
\vspace{0pt}
\centering
\resizebox{\linewidth}{!}{%
\begin{tikzpicture}[>=Latex]
\coordinate (Vupper) at (0,2.60);
\coordinate (Vlower) at (0,0.00);
\draw[dashed]
  (0,-0.75) -- (0,3.35);
\OSECHIthree{(Vupper)}{0}
\OSECHIthree{(Vlower)}{0}

\coordinate (VupperInner) at ($(Vupper)+(0,-0.35)$);
\coordinate (VlowerInner) at ($(Vlower)+(0, 0.35)$);

\draw[<->,thick]
  ($(VlowerInner)+(1.55,0)$)
  --
  ($(VupperInner)+(1.55,0)$)
  node[midway,right=3pt]
  {20~cm};

\node[
  anchor=east,
  align=right,
  font=\scriptsize
]
at (-1.55,2.85)
{plastic scintillator\\layers};

% arrows to the three scintillator layers
\draw[->,thin]
  (-1.45,2.85) -- (-0.90,2.73);

\draw[->,thin]
  (-1.45,2.85) -- (-0.90,2.53);

\draw[->,thin]
  (-1.45,2.85) -- (-0.90,2.33);

\node[
  anchor=east,
  align=right,
  font=\scriptsize
]
at (-1.55,2.15)
{detector\\enclosure};

\draw[->,thin]
  (-1.45,2.15) -- (-1.22,2.27);

\node at (0,-1.00)
  {Vertical setting};

\def\zenithangle{38}

\coordinate (C) at (4.75,1.30);

\coordinate (Upper) at ($(C)+(128:1.45)$);
\coordinate (Lower) at ($(C)+(-52:1.45)$);

\draw[densely dashed]
  ($(C)+(0,-1.80)$)
  --
  ($(C)+(0,1.80)$);

\draw[dashed]
  ($(C)+(128:2.00)$)
  --
  ($(C)+(-52:2.00)$);

\OSECHIthree{(Upper)}{\zenithangle}
\OSECHIthree{(Lower)}{\zenithangle}

\coordinate (UpperInner)
  at ($(Upper)+(-52:0.35)$);

\coordinate (LowerInner)
  at ($(Lower)+(128:0.35)$);

\coordinate (ArrowUpper)
  at ($(UpperInner)+(218:0.55)$);

\coordinate (ArrowLower)
  at ($(LowerInner)+(218:0.55)$);

\draw[<->,thick]
  (ArrowUpper)
  --
  (ArrowLower)
  node[
    midway,
    left=3pt,
    fill=white,
    inner sep=1pt
  ]
  {20~cm};

\draw[->]
  ($(C)+(90:0.60)$)
  arc[
    start angle=90,
    end angle=128,
    radius=0.60
  ];

\node at ($(C)+(109:0.84)$)
  {$\theta$};

% Label below
\node at (4.75,-1.00)
  {Inclined setting};

\end{tikzpicture}%
}

\end{minipage}
\hfill
\begin{minipage}[t]{0.39\textwidth}
\vspace{0pt}
\centering

\includegraphics[
  width=\linewidth
]{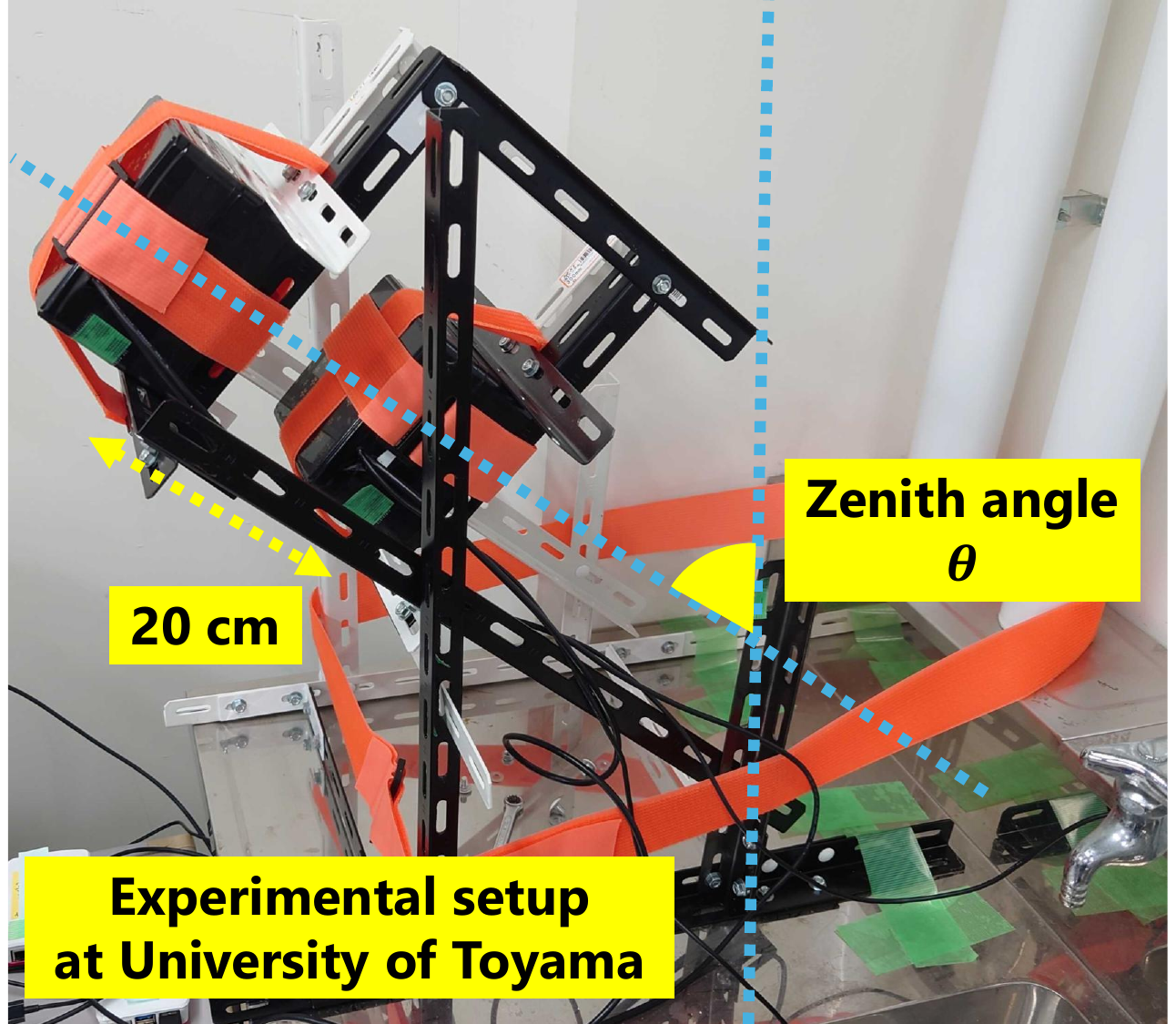}

\end{minipage}

% ============================================================
% Caption
% ============================================================
\caption{Two-detector telescope geometry~(left and middle) and a photograph of the experimental setup~(right). Each OSECHI detector contains three stacked plastic scintillator layers inside a detector enclosure as explained in Sec.~\ref{sec:structure}. The separation between the facing surfaces of the detector enclosures is fixed at $20$~cm and the relative alignment is maintained while the common telescope axis is rotated to the required zenith angle~$\theta$.}
\label{fig:geometry}

\end{figure}

To measure the zenith-angle dependence, it is important to select muons arriving from a certain range of directions. For this purpose, two OSECHI detectors are arranged as a directional telescope with their detection surfaces parallel to each other. The separation between the facing surfaces of the two detector enclosures is $20$~cm. Figure~\ref{fig:geometry} shows a schematic view of the two-detector geometry. The two OSECHI units used in this study are hereafter referred to as detectors A~(upper unit) and B~(lower unit). We defined the zenith angle~$\theta$ as the angle between the telescope axis and the vertical direction, as illustrated in Figure~\ref{fig:geometry}.

We rotated the two detectors together at fixed separation and alignment, so the geometric
acceptance of the telescope remained approximately constant. The amount of building material along the telescope axis varied with the pointing direction~(Appendix~\ref{sec:energy}).

\subsection{Performance of the individual OSECHI detectors}

\begin{figure}[h]
    \centering
    \includegraphics[width=0.70\textwidth]{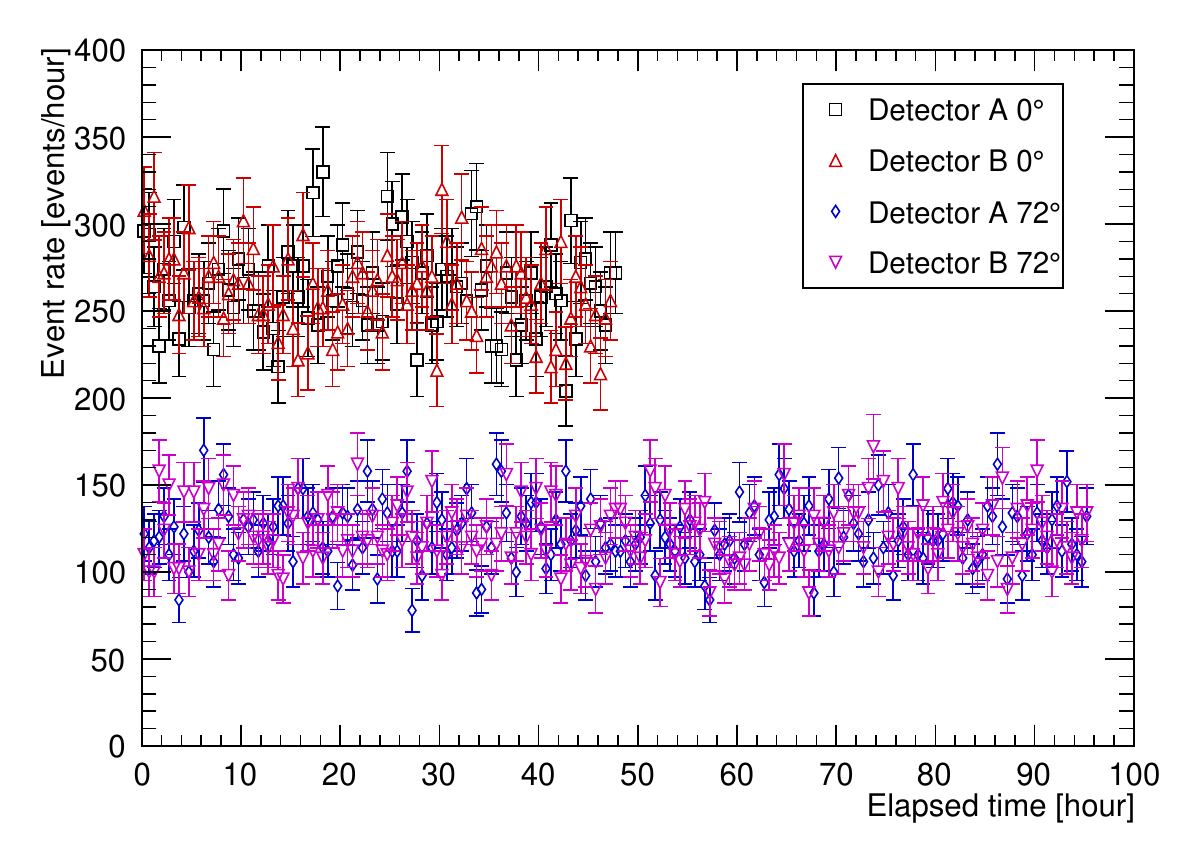}
    \caption{Event rate as a function of elapsed time measured with the two OSECHI detectors, A and B, at zenith angles of $0^{\circ}$ and $72^{\circ}$. Each point represents the event rate in a $30$-minute interval. At the zenith angle of $0^{\circ}$, the average event rates were $264.1 \pm 2.3~\mathrm{events/hour}$ and $262.1 \pm 2.3~\mathrm{events/hour}$ for detectors A and B, respectively, while at the zenith angle of $72^{\circ}$, they were $122.6 \pm 1.1~\mathrm{events/hour}$ and $122.2 \pm 1.1~\mathrm{events/hour}$, respectively, as summarised in Table~\ref{tab:rates}.}
    \label{fig:single_rate}
\end{figure}

To account for possible temperature-dependent variations in the MPPC response, the comparator threshold voltage of each detector was re-optimised using a threshold scan before each measurement to suppress noise while retaining the muon signal. The selected threshold was then kept fixed throughout that measurement. We monitored the stability of both detectors and compared their rates at nine zenith angles~($0^{\circ}$, $25^{\circ}$, $34^{\circ}$, $38^{\circ}$, $44^{\circ}$, $50^{\circ}$, $60^{\circ}$, $72^{\circ}$, and $83^{\circ}$). Figure~\ref{fig:single_rate} shows the local three-layer coincidence rates for detectors A and B as functions of elapsed time at  $\theta=0^{\circ}$ and $72^{\circ}$. At the zenith angle of $0^{\circ}$, the average rates were $264.1 \pm2.3~\mathrm{events/hour}$ for detector~A and $262.1 \pm 2.3~\mathrm{events/hour}$ for detector~B. At the zenith angle of $72^{\circ}$, the corresponding rates were $122.6 \pm 1.1~\mathrm{events/hour}$ and $122.2 \pm 1.1~\mathrm{events/hour}$, respectively. Table~\ref{tab:rates} summarises the zenith angles, live times of the measurements, and the event rates of the two detectors. These results demonstrate that both detectors could be operated stably and consistently over several days, providing the basis for the subsequent two-detector coincidence measurement.

\begin{table}[h]
    \centering
    \caption{Summary of live time and average observed rate at each zenith angle using two OSECHI detectors. The uncertainty in the event rate is only statistical.}
    \label{tab:rates}
    \begin{tabular}{ccccc}
        \hline
        Zenith angle $\theta$ & $\cos\theta$ & Live time & Event rate~(Detector~A) & Event rate~(Detector~B) \\
        & & [day] & [events/hour] & [events/hour] \\
        \hline
        $\phantom{0}0^{\circ}$  & $1.00$ & $2.0$ & $264.1\pm2.3$ & $262.1\pm2.3$ \\
        $25^{\circ}$ & $0.91$ & $3.0$ & $242.7\pm1.8$ & $240.9\pm1.8$ \\
        $34^{\circ}$ & $0.83$ & $2.5$  & $217.0\pm1.9$ & $220.2\pm1.9$ \\
        $38^{\circ}$ & $0.79$ & $2.0$ &  $207.4\pm2.1$ & $209.4\pm2.1$ \\
        $44^{\circ}$ & $0.72$ & $3.0$ & $194.2\pm1.6$ & $190.1\pm1.6$ \\
        $50^{\circ}$ & $0.64$ & $4.0$ & $174.6\pm1.4$ & $172.1\pm1.3$ \\
        $60^{\circ}$ & $0.50$ & $4.0$  & $148.4\pm1.2$ & $148.8\pm1.2$ \\
        $72^{\circ}$ & $0.31$ & $4.0$  & $122.6\pm1.1$ & $122.2\pm1.1$\\
        $83^{\circ}$ & $0.12$ & $3.5$  & $106.1\pm1.1$ & $102.7\pm1.1$\\
        \hline
    \end{tabular}
\end{table}

\subsection{Inter-detector coincidence selection}
During the measurement, each OSECHI detector was connected to a separate Raspberry Pi~5. Each OSECHI detector was equipped with its own global navigation satellite system~(GNSS) receiver~(GT-502MGG-N, Yuechung International Corp.). Each receiver supplied a one-pulse-per-second~(1~PPS) signal to the ESP32 microcontroller in the corresponding detector. These independent signals provided a common time reference for the two readout systems. For each event recorded by detector A, the event in detector B with the smallest absolute timestamp difference was selected, and the signed time difference was defined as $\Delta t=t_{\mathrm A}-t_{\mathrm B}$, where $t_{A}$ and $t_{B}$ denote the timestamps recorded for the selected events in detectors~A and B, respectively.

\begin{figure}[h]
    \centering
        \includegraphics[width=0.7\linewidth]{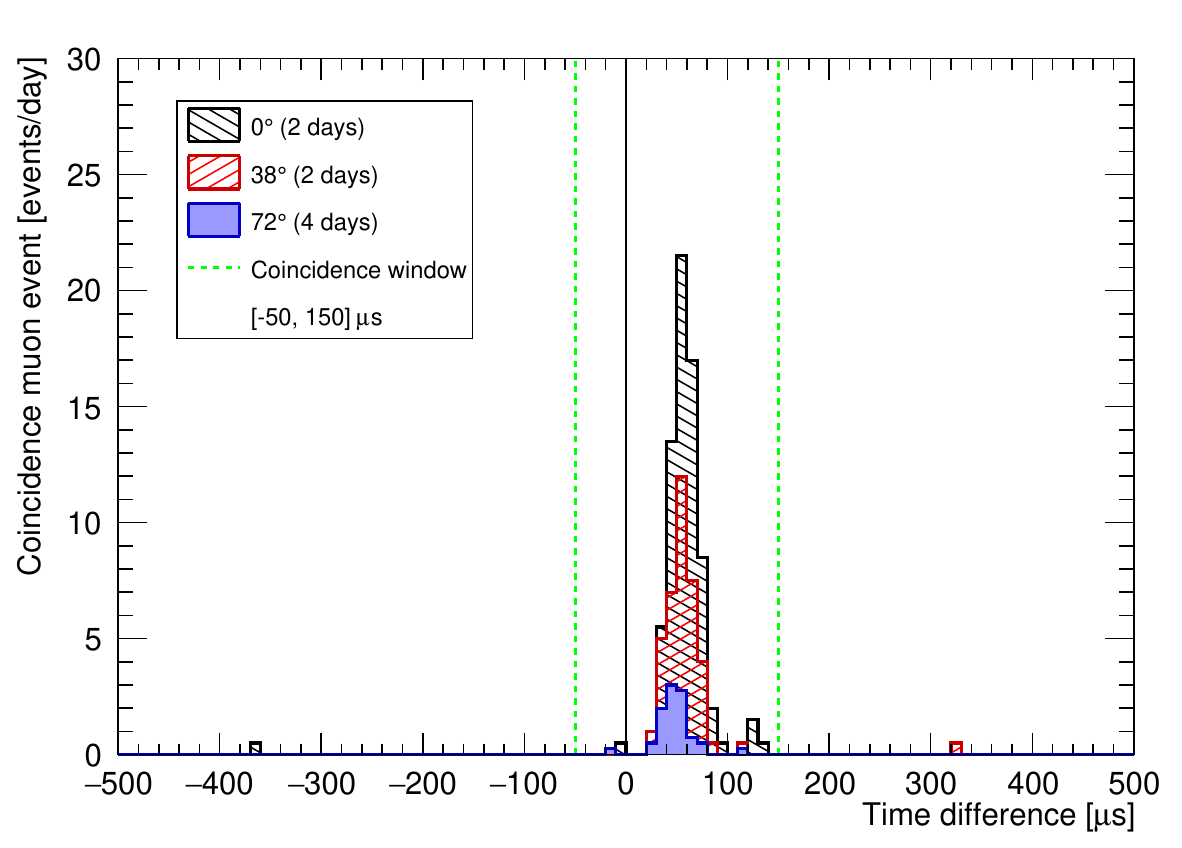}
        \caption{Time-difference distributions between the two OSECHI detectors for different zenith angles using GNSS-based timing synchronisation. The black right-diagonally hatched, red left-diagonally hatched, and blue filled histograms correspond to zenith angles of $0^{\circ}$, $38^{\circ}$, and $72^{\circ}$, respectively. The green vertical dashed lines indicate the coincidence window, $-50~\mu\mathrm{s} \le \Delta t \le +150~\mu\mathrm{s}$. A clear coincidence peak is observed around $\Delta t=50~\mu\mathrm{s}$ for all three zenith-angle settings, while the coincidence event rate decreases with increasing zenith angle. }
    \label{fig:time_difference}
\end{figure}

Figure~\ref{fig:time_difference} shows the time-difference distributions at zenith angles of $0^{\circ}$, $38^{\circ}$, and $72^{\circ}$. A clear coincidence peak is observed near $\Delta t=50~\mathrm{\mu}$s for all three settings, while the peak event rate decreases with increasing zenith angle. We selected event pairs within a $200~\mu$s window centred on the coincidence peak, from $-50$ to $+150~\mu$s. Table~\ref{tab:coincidence} gives the measured coincidence rates at all nine zenith angles.

\begin{table}[h]
    \centering
    \caption{Measured coincidence rates and estimated accidental-coincidence rates at each zenith angle. The accidental-coincidence rates were calculated from the average event rates of detectors A and B, assuming independent Poisson processes. The quoted uncertainties are statistical. The fit in Sec.~\ref{sec:zenith-dep} uses the eight settings from $0^{\circ}$ to $72^{\circ}$.\label{tab:coincidence}}
    \begin{tabular}{ccc}
        \hline
        Zenith angle $\theta$ & Coincidence rate & Accidental background rate\\
        & [events/day] & [events/day]\\
        \hline
        $\phantom{0}0^{\circ}$  & $71.5 \pm 6.0$ & $0.0923\pm0.0011$ \\
        $25^{\circ}$ & $65.0 \pm 4.7$ & $0.0780 \pm 0.0008$ \\
        $34^{\circ}$ & $46.0 \pm 4.3$ & $0.0637 \pm 0.0008$ \\
        $38^{\circ}$ & $37.5 \pm 4.3$ & $0.0579 \pm 0.0008$ \\
        $44^{\circ}$ & $37.7 \pm 3.5$ & $0.0492 \pm 0.0006$ \\
        $50^{\circ}$ & $29.5 \pm 2.7$ & $0.0401 \pm 0.0004$ \\
        $60^{\circ}$ & $18.3 \pm 2.1$ & $0.0294 \pm 0.0003$ \\
        $72^{\circ}$ & $10.0 \pm 1.6$ & $0.0200 \pm 0.0003$ \\
        $83^{\circ}$ & $\phantom{0}5.4 \pm 1.2$ & $0.0145\pm0.0002$ \\
        \hline
    \end{tabular}
\end{table}

The approximately $50~\mu\mathrm{s}$ displacement of the coincidence peak from $\Delta t=0$ is much larger than both the physical muon time of flight between the two detectors~(of the order of~$1~\mathrm{ns}$) and the intrinsic scintillation time scale. It is therefore interpreted as an instrumental timing offset between the two independent readout chains. Possible contributions include differences in electronic processing latency, firmware timing, and timestamp assignment relative to the common GNSS timing reference. We did not independently determine the source of the offset. The coincidence peak remained
at approximately the same time difference across the zenith-angle settings, so we used the same window throughout.

\subsection{Estimation of accidental background rate}

In addition to the correlated muon events as demonstrated in Figure~\ref{fig:time_difference}, accidental coincidences can occur when independent events are recorded by the two OSECHI detectors within the coincidence window. Assuming that the uncorrelated events in detectors A and B follow independent Poisson processes, the accidental-coincidence rate at each zenith angle can be estimated from the average event rates of the two detectors as

\begin{equation}
    R_{\mathrm{acc}}(\theta)\simeq r_A(\theta)r_B(\theta)W, \label{eq:acc}
\end{equation}

\noindent where $r_{A}(\theta)$ and $r_{B}(\theta)$ are the average single-detector event rates measured at zenith angle~$\theta$, and $W=200~\mu\mathrm{s}$ is the full width of the coincidence window. Since the expected number of uncorrelated events within a single coincidence window is very low for both detectors, the probability of multiple accidental events occurring within the same window can be neglected.

Table~\ref{tab:coincidence} also gives the accidental-coincidence rate calculated at each zenith angle using equation~(\ref{eq:acc}). The accidental contribution decreases with increasing zenith angle because the single-detector event rates also decrease. At all measured angles, the estimated accidental-coincidence rate is substantially lower than the statistical uncertainty of the measured coincidence rate. For example, at the zenith angle of $72^{\circ}$, the accidental-coincidence rate is $R_{\mathrm{acc}}(72^{\circ})=0.0200\pm0.0003~\mathrm{events/day}$, compared with the measured coincidence rate of $10.0\pm1.6~\mathrm{events/day}$ as listed in Table~\ref{tab:coincidence}. Therefore, the accidental background has a negligible effect on the measured zenith-angle dependence, and no background subtraction was applied in this study.

\section{Results} \label{sec:result}

We measured the zenith-angle dependence of the cosmic-ray muon rate at the University of Toyama, Japan, from July to September 2026. In this section, we present the measured coincidence rates and determine the angular-distribution exponent~$n$.

\subsection{Zenith-angle dependence} \label{sec:zenith-dep}

Following the procedure described in the previous section, measurements were performed with the two OSECHI detectors at several zenith angles. The measured coincidence rate can be expressed as

\begin{equation}
    R(\theta)=I(\theta)\,\mathcal{A}\,\varepsilon,    
\end{equation}

\noindent where $I(\theta)$ is the intensity of muons reaching the telescope after passage through the building, averaged over the directions accepted at the nominal angle $\theta$. Here $\mathcal{A}$ is the geometric acceptance and $\varepsilon$ is the combined detection efficiency. The fixed telescope geometry gives approximately the same $\mathcal{A}$ at all settings. The comparator thresholds varied little between settings after re-optimisation, so we treated the combined detection efficiency as constant in the fit. Any residual variation in the detection efficiency represents an unquantified systematic uncertainty.

The measured angular dependence reflects both the muon intensity incident on the
building and the amount of shielding along each direction. The indoor rates alone do not determine the relative contributions of atmospheric propagation and local
shielding. Near the horizon, using a plane-parallel approximation for the atmosphere overestimates the muon flight path from a given production altitude~\cite{ParticleDataGroup:2024cfk, Grieder:2001ct}. At the most inclined setting~($83^{\circ}$), the telescope axis also crosses a neighbouring building. For these reasons, we show the $83^{\circ}$ measurement for reference and restrict the fit of $R(\theta) = R_{0} \cos^{n} \theta$ to the eight settings  from $0^{\circ}$ to $72^{\circ}$. 

\begin{figure}[h]
    \centering
    \includegraphics[width=0.70\textwidth]{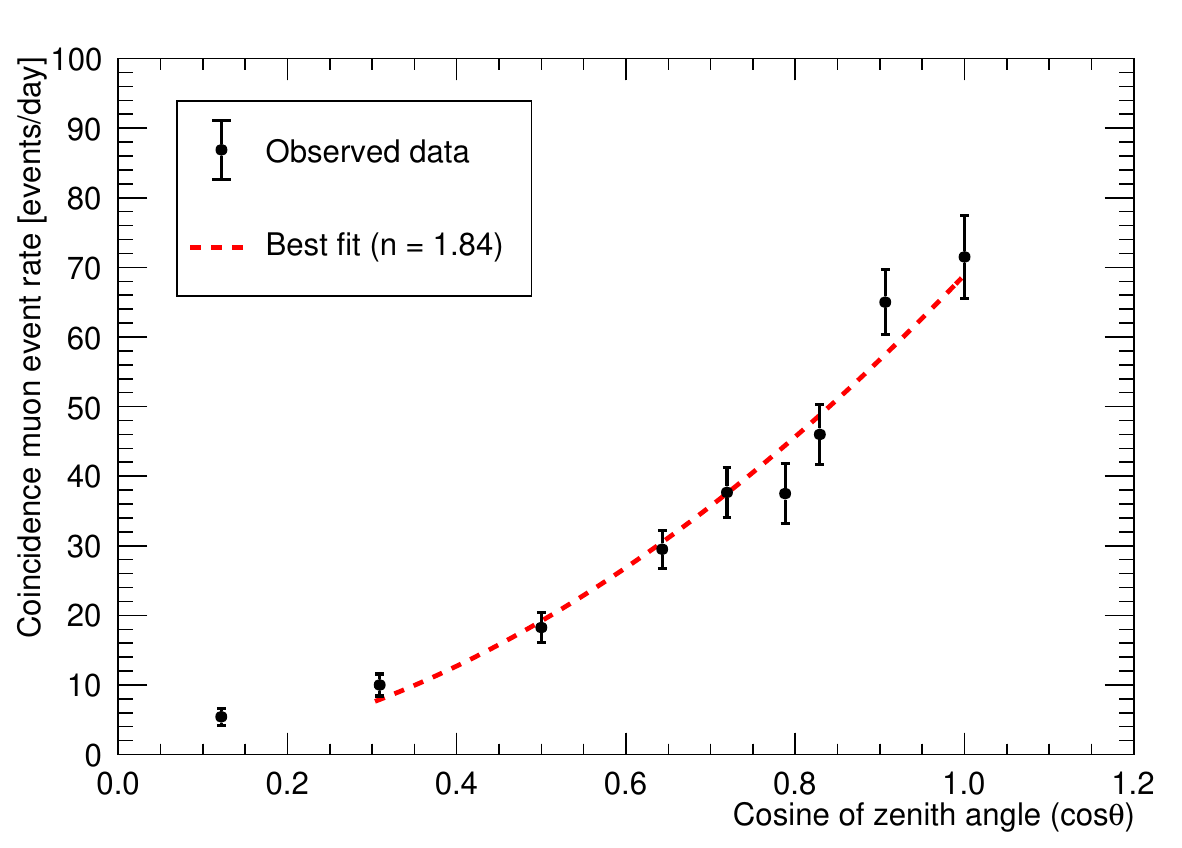}
    \caption{Two-detector coincidence rate as a function of $\cos\theta$ for all nine OSECHI telescope settings. The black points show the measured rates with statistical uncertainties. The red dashed curve shows the best fit of $R(\theta)=R_{0}\cos^{n}\theta$ to the eight settings from $0^{\circ}$ to $72^{\circ}$. The leftmost point ($\theta=83^{\circ}$) is shown for reference and was excluded from the fit. The fit gives an exponent of $n=1.84\pm0.14$ and a vertical coincidence rate of $R_0=68.9\pm3.6$~events/day, with $\chi^{2}=7.85$ for six degrees of freedom. The quoted parameter uncertainties are the symmetric statistical errors returned by the fit.}
    \label{fig:angular}
\end{figure}

Figure~\ref{fig:angular} shows the measured coincidence rates and the best-fit curve. We fitted the eight rates by weighted least squares, with both parameters free and weights given by the inverse statistical variances. The fit gave $n = 1.84 \pm 0.14$ and $R_{0} = 68.9 \pm 3.6$~events/day, with $\chi^{2} = 7.85$ for six degrees of freedom. The quoted uncertainties are the symmetric statistical errors from the fit. The measured rate at $83^{\circ}$ was $5.4\pm1.2$~events/day, whereas extrapolating the fitted function gives about $1.4$~events/day. Although the geometric acceptance of the telescope remains unchanged, each measurement samples a finite range of zenith angles. Near the horizon, the increase in muon intensity towards smaller zenith angles may outweigh the decrease towards larger zenith angles within this range. The curvature of the atmosphere and variations in shielding across the accepted directions may also contribute to the observed deviation. The relative contributions of these effects were not quantified in this study.

\subsection{Comparison with earlier measurements and implications for laboratory exercises}

To assess the validity of the zenith-angle exponent $n$ obtained with the compact OSECHI telescope, we compare our result with earlier measurements. Because $n$ depends on the muon momentum threshold, we estimated the cutoff momentum imposed by the building overburden for each telescope setting. The measurements were conducted on the ground floor of the Science Building at the University of Toyama. We used tabulated muon ranges in concrete to determine the minimum incident momentum needed to traverse the building material along the telescope axis~(Appendix~\ref{sec:energy}). For the eight settings included in the fit, this threshold ranged from $0.27~\mathrm{GeV}/c$ at $0^{\circ}$ to $1.36~\mathrm{GeV}/c$ at $72^{\circ}$.

\begin{figure}[h]
    \begin{center}
        \includegraphics[width=0.9\textwidth]{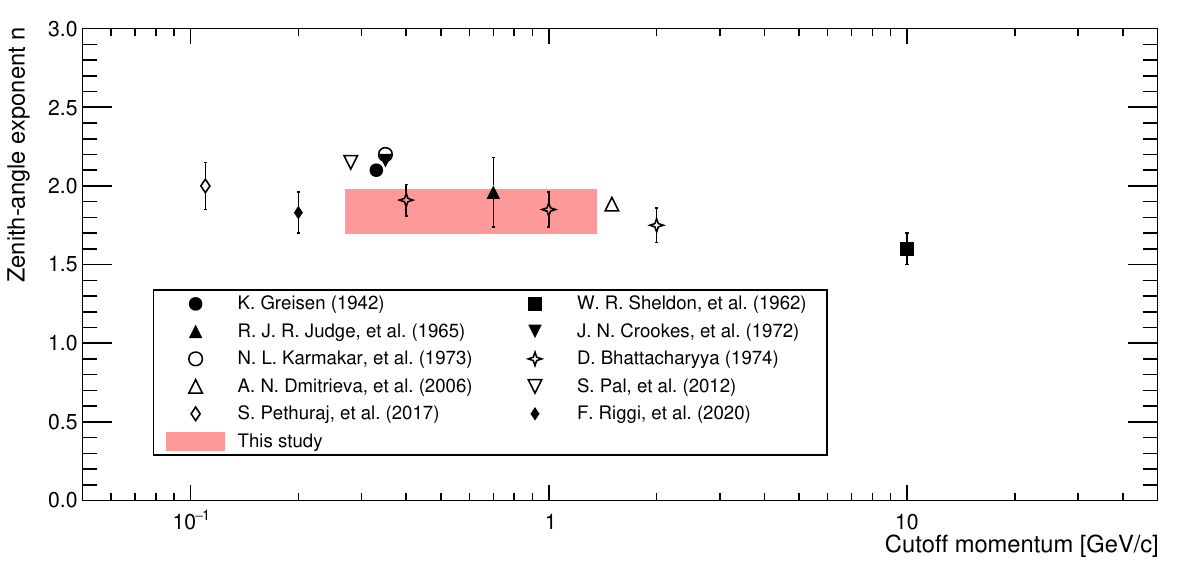}
        \caption{Zenith-angle exponent~$n$ as a function of muon cutoff momentum. The shaded rectangle shows the OSECHI result. Its horizontal extent spans the estimated on-axis cutoff momenta for the eight settings used in the fit, from $0.27~\mathrm{GeV}/c$ at $0^{\circ}$ to $1.36~\mathrm{GeV}/c$ at $72^{\circ}$. Its vertical extent represents the statistical uncertainty on the fitted exponent, $n=1.84\pm0.14$. The black symbols show earlier ground-level measurements. The values for Refs.~\cite{Greisen1942,Sheldon1962,Judge1965,Crookes1972,Karmakar1973,Bhattacharyya1974} were taken from Grieder's compilation~\cite{Grieder:2001ct}, and the more recent values were taken from Refs.~\cite{Dmitrieva2006,Pal:2012zz,Pethuraj:2017pyv,Riggi:2020ctk}.}
        \label{fig:comparison}
    \end{center}
\end{figure}

Figure~\ref{fig:comparison} compares the fitted exponent with earlier ground-level measurements~\cite{Greisen1942, Sheldon1962, Judge1965, Crookes1972, Karmakar1973, Bhattacharyya1974, Dmitrieva2006, Pal:2012zz, Pethuraj:2017pyv, Riggi:2020ctk}. For an integral intensity measurement, the quoted cutoff is the lower momentum limit of the integral\footnote{For example, Crookes and Rastin~\cite{Crookes1972} reported a cutoff of $0.35~\mathrm{GeV}/c$ for their telescope and absorber, while Bhattacharyya~\cite{Bhattacharyya1974} used a range spectrograph to measure integral spectra over $0.4$--$3~\mathrm{GeV}/c$.}. The exponent obtained in this study is comparable to those reported in earlier measurements. However, because the effective momentum threshold varies with the zenith angle in our experimental setup, this comparison remains qualitative.

To evaluate the feasibility of the proposed one-week laboratory exercise, we estimated the statistical precision achievable with shorter exposures. The eight settings used in the present fit had a combined live time of 24.5 days and yielded a relative statistical uncertainty of about $8\%$ on the zenith-angle exponent~$n$. For example, measurements at five zenith angles ($0^{\circ}$, $25^{\circ}$, $44^{\circ}$, $60^{\circ}$, and $72^{\circ}$) with a live time of $24$~hours at each setting would yield approximately $200$~coincidence events in total. The relative statistical uncertainties on the individual rates would range from approximately $12\%$ to $32\%$, and the estimated statistical uncertainty on the exponent~$n$ would be approximately~$0.25$. With continuous data acquisition, these measurements could be completed within five days, leaving two days for detector preparation and data analysis.

\section{Further educational applications of the OSECHI detector} \label{sec:program}

This section presents several extensions of the OSECHI detector beyond the measurement of the zenith-angle dependence. Owing to its compact size, portability, and autonomous operation, the OSECHI detector can be used to investigate temporal and spatial variations in the cosmic-ray muon rate. Possible topics include long-term monitoring of atmospheric effects, measurements at different altitudes or under different shielding conditions, and studies of the east-west effect. These measurements are suitable for extended laboratory activities or undergraduate research projects requiring longer data-taking periods and more detailed environmental corrections.

\subsection{Atmospheric pressure and temperature effects on the muon rate}
The portability and autonomous operation of OSECHI make it suitable for long-term monitoring of the cosmic-ray muon rate. Surface pressure changes affect the amount of atmospheric material above the detector, while variations in atmospheric temperature modify the density profile and the competition between meson interaction and decay~\cite{Barrett:1952woo, MACRO:1997teb}. A multi-year analysis of data from the Global Muon Detector Network has demonstrated that ground-level muon measurements can be used to quantify both atmospheric-pressure and temperature effects~\cite{Mendonca:2019ufr}. By recording the muon rate together with pressure, local temperature, and meteorological data, students can investigate correlations between cosmic-ray intensity and atmospheric conditions.

\subsection{Altitude and shielding dependence}

A second application is to compare muon rates at different altitudes or beneath
different amounts of shielding. Decay and energy loss in the atmosphere shape the
muon flux reaching a building. Its floors and walls can then stop lower-momentum
muons before they reach the detector. Measurements at different atmospheric depths have demonstrated the altitude dependence of the muon intensity~\cite{Beatty:2004jt}, while underground observations at Matsushiro and Kamiokande-II illustrate the strong dependence of the effective muon-energy threshold on the overburden~\cite{Matsushiro:1991jzi}. Students could measure the effect of shielding by comparing indoor and open-sky rates at the same altitude with the telescope in the same orientation. They could also compare rates on different floors of a school. To study altitude, they could repeat the open-sky measurement at a mountain site with the telescope in the same orientation. In an earlier outreach programme for high-school students, some of the authors explored the use of a single OSECHI detector for muon imaging of ancient Japanese burial mounds~\cite{Ohtsuka:2023zwv}.

\subsection{East-west asymmetry of cosmic-ray muons}

Two OSECHI detectors can also be used as a directional telescope to investigate the east-west asymmetry of cosmic rays. The geomagnetic field preferentially selects the trajectories of charged primary cosmic rays, producing an azimuthal dependence in the intensity of secondary particles observed near the ground~\cite{Riggi:2020ctk}. Measurements can be performed by fixing the zenith angle and alternately orienting the detector pair towards the east and west. The expected east–west asymmetry is smaller than the variation with zenith angle. Resolving it would require longer exposures and careful characterisation of the telescope acceptance and the shielding in each direction.

\section{Conclusion} \label{sec:conclusion}

We operated two compact OSECHI detectors as a directional muon telescope at nine
zenith-angle settings between $0^{\circ}$ and $83^{\circ}$. Over the angular range used in the fit, the coincidence rate decreased from $71.5\pm6.0$~events/day at $0^{\circ}$ to $10.0 \pm 1.6$~events/day at $72^{\circ}$. Fitting $R(\theta) = R_{0} \cos^{n} \theta$ to the eight rates in this range gave $n = 1.84\pm0.14$~(statistical uncertainty). The fitted exponent is comparable in magnitude to those of earlier ground-level measurements, with the comparison limited by the angle dependence of the building overburden. The eight fitted settings accounted for $24.5$~days of the $28$-day total live time and yielded a relative statistical uncertainty of about $8\%$ on the zenith-angle exponent~$n$.

Based on the measured rates, a five-day measurement at five selected zenith angles is expected to yield approximately $200$~coincidence events, with an estimated statistical uncertainty of approximately $0.25$ on the exponent~$n$. These results support the technical and practical feasibility of the proposed one-week laboratory programme. In its basic form, the activity is suitable for advanced secondary-school outreach or an introductory undergraduate laboratory, introducing students to scintillation detection, coincidence measurements, counting statistics, and model fitting. The same apparatus can support a longer undergraduate research project. Further applications include monitoring atmospheric effects, comparing muon rates at different altitudes or under different shielding conditions, and investigating the east-west effect.

\ack{We thank M.~Kakizaki for kindly providing part of his laboratory space for the OSECHI experiment. We thank Y.~Takemoto from Kamioka Observatory, Institute for Cosmic Ray Research, the University of Tokyo for technical support in fabricating the 3D-printed jig and connecting the GNSS receiver to the readout circuit. We are also grateful to A.~Yankelevich from the University of Toyama for carefully reviewing the manuscript and providing valuable suggestions to improve English. We used OpenAI's ChatGPT to help draft and revise the manuscript text and figure captions. We checked the numerical statements against our analysis and reviewed the final wording.}

\funding{This work was supported by the University of Toyama President's Discretionary Budget~(M.~Fujiwara and Y.~Nakano), JSPS KAKENHI Grant Numbers 24H02243 and 26HT0063~(Y.~Nakano), the SOKENDAI Social Liaison Program~(M.~Shoji), and the Preparation Cost for New Education and Research Projects of the Institute for Radiation Sciences, The University of Osaka~(K.~Ueno).}

\roles{R.~Futatsugi developed initial quantitative and qualitative methodologies and frameworks. M.~Kiriyama collected the measurement data with two OSECHI detectors, monitored the status of the experimental setup, and checked the data quality. M.~Fujiwara and Y.~Nakano coordinated the team and supervised the refinement of the methods, the interpretation of the results, and the drafting and revision of the manuscript. S.~Takahashi contributed to the development of the software used to acquire and process the GNSS timing data. C.~Yamada, M.~Shoji, and K.~Ueno contributed to the initial performance evaluation of the readout electronics. The other authors contributed to the development of research methods or tools and reviewed and edited the manuscript.}

\data{The data supporting the findings of this study are publicly available through the OSECHI data repository at \url{https://osechi.gitlab.io/en/datasets/2026-osechi-toyama/}. The data collected in this study and the analysis code used to obtain the results presented in this paper are publicly available on Zenodo at~\url{https://doi.org/10.5281/zenodo.25366004}.}

\appendix

\section{Estimation of the effective muon cutoff momentum} \label{sec:energy}

For each zenith-angle setting, we estimated the minimum momentum a muon needed on entering the building material to reach the telescope along its axis. The telescope was located on the first floor of the Faculty of Science building. We used a cross
section of the four-storey part of the building to identify the concrete slabs and walls crossed by each central trajectory. For the $83^{\circ}$ setting, we also included the neighbouring Faculty of Education building. We modelled the floor and roof slabs as $12$~cm thick and the walls as $27$~cm thick. For each setting, we summed the distances a muon would travel through these layers along the telescope axis, accounting for the angle of incidence. Multiplying the total distance by the concrete density~$(2.3~\mathrm{g/cm^{3}})$ gave the mass per unit area. Taking this value as the required muon range, we obtained the corresponding incident momentum by linear interpolation in the range table for shielding concrete~\cite{Groom:2001kq}.

Table~\ref{tab:cutoff} lists the estimated on-axis thresholds. For the eight settings used in the fit, $p_{\mathrm{cut}}$ ranges from $0.27~\mathrm{GeV}/c$ at $0^{\circ}$ to $1.36~\mathrm{GeV}/c$ at $72^{\circ}$. At the excluded $83^{\circ}$ setting, the estimate is $2.11~\mathrm{GeV}/c$. Individual trajectories within the telescope acceptance may cross different amounts of material. These thresholds refer to the momentum at entry into the building. Estimating the fraction of muons transmitted would also require the incident momentum spectrum in each direction and the angular acceptance of the telescope.

\begin{table}[h]
    \begin{center}
    \caption{Estimated incident muon momentum thresholds along the telescope axis at each zenith-angle setting. Floor slabs include roofs. The threshold is slightly lower at $38^{\circ}$ than at $34^{\circ}$ because the shorter path through the wall more than offsets the longer path through the three floor slabs.}
    \label{tab:cutoff}
        \begin{tabular}{cccc}
            \hline
            Zenith angle & Floor slabs & Walls & $p_\mathrm{cut}$~[$\mathrm{GeV}/c$] \\
            \hline
            $0^\circ$  & $3$ & $0$ & $0.27$ \\
            $25^\circ$ & $3$ & $0$ & $0.29$ \\
            $34^\circ$ & $3$ & $1$ & $0.50$ \\
            $38^\circ$ & $3$ & $1$ & $0.49$ \\
            $44^\circ$ & $2$ & $2$ & $0.58$ \\
            $50^\circ$ & $3$ & $3$ & $0.78$ \\
            $60^\circ$ & $3$ & $3$ & $0.80$ \\
            $72^\circ$ & $4$ & $5$ & $1.36$ \\ \hline
            $83^\circ$ & $2$ & $10$ & $2.11$ \\
            \hline
        \end{tabular}
    \end{center}
\end{table}

\FloatBarrier

\bibliographystyle{elsarticle-num}
\bibliography{main}

\end{document}